\documentclass[conference,10pt]{IEEEtran}
\usepackage{epsfig,rotating,setspace,latexsym,amsmath,epsf,amssymb,amsfonts,bm,subfigure,epstopdf,cite,authblk,bbm,mathtools,amsthm,algorithm,color,systeme,mathtools,amsmath,derivative,bigints}

\usepackage{tikz}
\usetikzlibrary{arrows.meta}
\usepackage{graphicx}
\usepackage[utf8]{inputenc}
\usepackage[T1]{fontenc}
\usepackage[thinc]{esdiff}
\usepackage[noend]{algpseudocode}
\theoremstyle{plain}

\newtheorem{theorem}{Theorem}

\algrenewcommand\algorithmicforall{\textbf{foreach}}
\algrenewcommand\algorithmicindent{.8em}
\usepackage{tabularx}

\IEEEoverridecommandlockouts
\allowdisplaybreaks

\begin{document}

\title{ Information Freshness with Multi-Channel \\ Rateless Codes }

\author{Subhankar Banerjee \qquad Sennur Ulukus\\
\normalsize Department of Electrical and Computer Engineering\\
\normalsize University of Maryland, College Park, MD 20742\\
\normalsize \emph{sbanerje@umd.edu} \qquad \emph{ulukus@umd.edu} }

\maketitle

\begin{abstract}
    We study a time-slotted status update system with a source, a transmitter, $c$ parallel erasure channels, and a receiver. The transmitter employs a repetition-based rateless coding mechanism to send an update packet from the source to the receiver. Each update packet consists of $k$ sub-packets. The receiver is able to decode a packet only upon receiving the corresponding $k$ distinct sub-packets. We derive a lower bound on the minimum average age of information of the receiver. We characterize structural properties of an optimal policy for $k=c=2$. Inspired by these structural properties, we propose $4$-threshold policies for general $k$ and $c$. For any admissible choice of finite thresholds, we derive an exact average-age expression and an explicit upper bound for a $4$-threshold policy. Furthermore, we study two specific $4$-threshold policies that provide a $ 2$-approximation guarantee.
\end{abstract}

\section{Introduction}
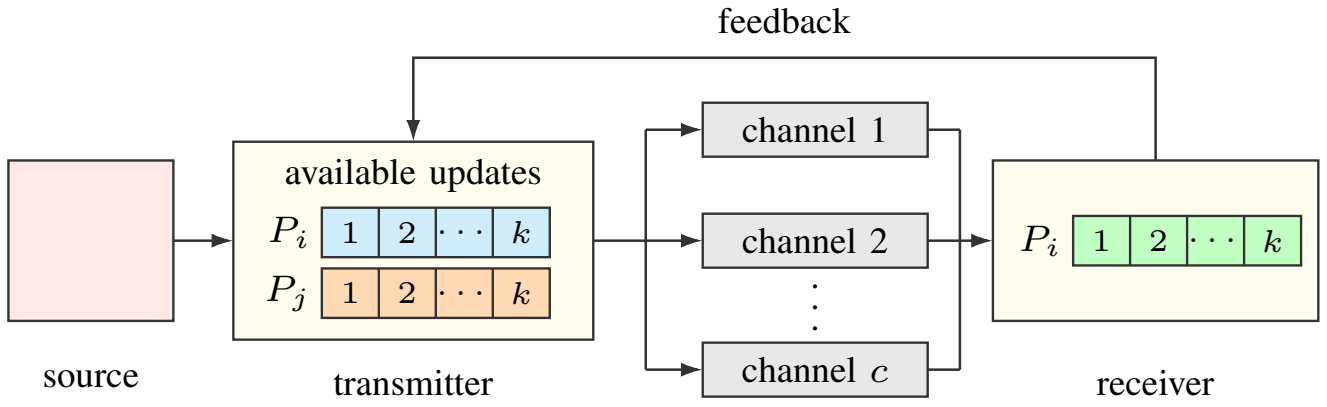
\begin{figure}[t]
    \centering
    \resizebox{0.98\columnwidth}{!}{%
    \begin{tikzpicture}[
  x=1mm, y=1mm,
  font=\fontsize{7}{9}\selectfont,
  block/.style={draw=black!80, line width=.45pt, inner sep=0pt, outer sep=0pt},
  channel/.style={block, fill=black!9, minimum width=15mm, minimum height=3.6mm},
  wire/.style={draw=black!80, line width=.48pt},
  flow/.style={wire, -{Latex[length=1.45mm,width=.95mm]}},
  row label/.style={anchor=east, inner sep=0pt},
  cell text/.style={font=\fontsize{6}{8}\selectfont, inner sep=0pt},]
  \node[block, fill=red!9, minimum width=11mm, minimum height=10.7mm]
    (source) at (5.5,0) {};
  \node[block, fill=yellow!7, minimum width=24mm, minimum height=13.2mm]
    (transmitter) at (27,0) {};
  \node[block, fill=yellow!7, minimum width=21.7mm, minimum height=10.7mm]
    (receiver) at (76.5,0) {};

  \node[anchor=north] at (5.5,-7.4) {source};
  \node[anchor=north] at (27,-7.4) {transmitter};
  \node[anchor=north] at (76.5,-7.4) {receiver};
  \node[inner sep=0pt] at (27,4.35) {available updates};

  \foreach \left/\level/\packet/\shade in
    {20.9/0.55/i/cyan!17,20.9/-3.5/j/orange!30,71/0/i/green!24} {
    \node[row label] at ({\left-.65},\level) {$P_{\packet}$};
    \draw[block,fill=\shade]
      (\left,{\level-1.65}) rectangle ({\left+15.2},{\level+1.65});
    \foreach \boundary in {1,2,3} {
      \draw[block] ({\left+3.8*\boundary},{\level-1.65})
        -- ++(0,3.3);}
    \foreach \index/\labeltext in {0/1,1/2,2/{\cdots},3/k} {
      \node[cell text] at ({\left+3.8*(\index+.5)},\level) {$\labeltext$};}}

  \node[channel] (channel1) at (53.8,7.4) {channel 1};
  \node[channel] (channel2) at (53.8,0) {channel 2};
  \node[inner sep=0pt] at (53.8,-3.4) {$\vdots$};
  \node[channel] (channelc) at (53.8,-8.6) {channel $c$};

  \draw[flow] (source.east) -- (transmitter.west);
  \draw[wire] (transmitter.east) -- (42.5,0);
  \draw[wire] (42.5,7.4) -- (42.5,-8.6);
  \draw[wire] (63.45,7.4) -- (63.45,-8.6);
  \foreach \suffix/\level in {1/7.4,2/0,c/-8.6} {
    \draw[flow] (42.5,\level) -- (channel\suffix.west);
    \draw[wire] (channel\suffix.east) -- (63.45,\level);}
  \draw[flow] (63.45,0) -- (receiver.west);

  \draw[flow] (receiver.north) -- (76.5,12.2)
    -- node[above=1pt] {feedback} (27,12.2) -- (transmitter.north);
    \end{tikzpicture}}
    \caption{Multi-channel rateless code status updating system.}
    \label{fig1}
    \vspace*{-0.4cm}
\end{figure}

In the literature, the age of information has been studied extensively for various networked systems. Some works consider scheduling and packet replacement in systems where a transmitter employs a repetition-based rateless coding mechanism to encode an update packet \cite{feng2019age,banerjee2024wiopt}. Under this rateless coding scheme, the transmitter encodes a packet into $k\in\mathbb{N},\ k\geq 1$ distinct sub-packets, and a receiver can decode a packet if it receives all the $k$ corresponding sub-packets. In this work, we study age minimization in a system where a transmitter employs a repetition-based rateless coding mechanism and communicates with a receiver through $c\in\mathbb{N},\ c\geq 1$ parallel erasure channels. We pictorially represent our studied network model in Fig.~\ref{fig1}. For simplicity of presentation, we refer to the age of information of the receiver as the age of the receiver throughout the paper.

In \cite{feng2019age} and \cite{banerjee2024wiopt}, the authors study information freshness for a rateless coding transmission scheme. They characterize structural properties of optimal policies that decide whether to continue transmitting a partially received packet or discard it and sample a fresh packet. The latter work additionally considers energy-harvesting constraints. In \cite{javani2020erasure}, the authors consider updates consisting of $k$ sub-packets, all of which must be successfully received for decoding. They study policies that discard an update when the number of consecutive erasures on its current sub-packet reaches a sub-packet-specific threshold. They derive an average-age expression for a given threshold vector and bounds on the minimum average age within this policy class. Their decisions depend on the current sub-packet and its erasure count, whereas our proposed policy also uses the receiver's age, the ages of unfinished packets, and their reception progress, i.e., how many sub-packets have been successfully transmitted for each packet.

Chen et al.~\cite{chen2021multipacket} consider a multi-source system with frame-based stochastic arrivals and propose a Whittle index policy for user scheduling. At the beginning of each frame, each source generates an update stochastically, and the update contains a random number of sub-packets. An unfinished update carries over to the next frame unless a new update from the same source arrives and replaces it. In our system, sampling and replacing are decisions made by the transmitter. Lin et al.~\cite{lin2024ratelessmulticast} study rateless-coded multicast transmission to multiple receivers interested in the same information. Each receiver decodes an update after receiving $k$ coded sub-packets belonging to that update. Using reception feedback, the source decides whether to continue transmitting the current packet so that additional receivers can decode it or start a fresh packet. They characterize structural properties of optimal policies for minimizing the receivers' total average age. In our system, service of a packet ends once the sole receiver decodes it.

The works in \cite{feng2019age,banerjee2024wiopt,javani2020erasure,chen2021multipacket,lin2024ratelessmulticast} all consider a single communication channel, thus permitting at most one sub-packet transmission per slot. Our parallel channels additionally allow simultaneous transmission of distinct sub-packets, replication of a sub-packet, and service of different packets, introducing the scheduling decisions discussed in the subsequent paragraphs. In \cite{chiariotti2023preemption}, the authors consider periodic packet generation over $c$ parallel queues with exponential service times. Each packet is encoded into $c$ coded sub-packets, transmitted each sub-packet in one queue, and is decoded upon reception of any $k$ of them. The queues evolve independently, and decoding of a packet does not discard outstanding sub-packets. When an arrival finds a queue full, the oldest sub-packet in that queue is discarded. They characterize latency and peak-age distributions for different values of the queue size. Their preemption rule is governed by buffer occupancy, whereas our transmitter controls sampling, discarding, and channel allocation using the receiver's age, packet ages, and reception progress to minimize time-average age of the receiver.

Prior work \cite{feng2019age} highlights a trade-off between the freshness of an update and the progress already made toward its decoding. Continuing the transmission of a partially received packet preserves the successfully received sub-packets and reduces the number of additional receptions required to decode the packet. However, the packet becomes older while its transmission continues, and its eventual delivery may reset the receiver's age to a relatively large value. Alternatively, the transmitter can discard the packet and restart transmission with a freshly sampled packet. This provides an opportunity to deliver more recent information, but loses the reception progress accumulated for the discarded packet and may delay the next successful decoding. Thus, the transmitter must balance the time required to complete an update with the freshness of the information delivered. This trade-off is also present in our system, where the availability of $c$ parallel channels introduces additional scheduling and channel allocation decisions.

Even when the transmitter has no partially received packet, it can allocate channels to distinct sub-packets of a freshly sampled packet, transmit multiple copies of a sub-packet, or divide the channels among multiple freshly sampled packets. When a partially received packet is present, the transmitter can devote channels to its remaining sub-packets, discard it, sample a fresh packet and restart, or serve it together with a fresher packet. Transmitting a missing sub-packet across multiple channels (i.e., replication) increases the probability of receiving that sub-packet, whereas transmitting distinct sub-packets can yield several new receptions in one slot. Serving different packets in parallel can preserve the progress of an older packet while preparing a fresher packet for a subsequent delivery. Consequently, age minimization requires joint decisions on packet sampling, retention, and channel allocation, accounting for both packet ages and reception progress.

In this work, we first derive a lower bound on the minimum average age over all causal policies. We then characterize structural properties of an optimal policy for $k=c=2$. Inspired by these structural properties, we propose a $4$-threshold scheduling policy for general $k$ and $c$. We derive an explicit upper bound on its average age and obtain a finite system of equations for evaluating its exact average age for any admissible choice of finite thresholds. This characterization allows us to compare policies and optimize the thresholds over a given collection of $4$-threshold policies. Furthermore, we propose two policies, each of which provides a universal $2$-approximation guarantee. Both policies belong to the set of $4$-threshold policies.  Thus, these policies achieve an average age no greater than twice the optimum over all causal policies, for all packet sizes, numbers of channels, and channel success probabilities. Due to space limitations, we omit the proofs of our results, which we will provide in a journal version.

\section{System Model and Problem Formulation}
We consider a time-slotted system with slots indexed by $t=1,2,\ldots$. We denote the $i$th sampled packet by $P_{i}$ and the $j$th sub-packet of it by $P_{i}^{(j)}$, where $j\in\{1,2,\cdots,k\}$. A packet is decoded by the receiver only after each of its $k$ sub-packets has been successfully received and we say that the corresponding packet is delivered to the receiver. In a slot, each of the $c$ channels can transmit one sub-packet, and a sub-packet can be repeated on different channels. A repeated reception of the same sub-packet provides no additional decoding progress. Each channel transmission succeeds with probability $q\in(0,1]$. We assume that the channel outcomes are independent across channels and time slots. Sampling of fresh packets and transmission of sub-packets occur at the beginning of each slot. At the end of each slot, the receiver reports which distinct sub-packets are successfully received through an instantaneous, error-free feedback channel.

We consider a generate-at-will model, \cite{YatesSurvey,akar2025age}, i.e., the transmitter can sample a packet whenever it wants. We denote all the information available to the transmitter till the beginning of time $t$ with $\mathcal{F}_{t}$. At the beginning of time $t$, under a causal policy $\pi$, the transmitter makes sampling, discarding, and transmission decisions based on $\mathcal{F}_{t}$. The channel outcomes in slot $t$ are independent of $\mathcal F_t$. We denote the set of all causal policies with $\Pi$. We denote the age of the receiver at time $t$ for a policy $\pi\in\Pi$ by $v_{r}^{\pi}(t)$, which we define as the elapsed time till time $t$ since the sampling time of the freshest decoded packet available at the receiver. We say that a packet is active if it has been sampled but has neither been decoded nor discarded. After the sampling, discarding, and transmission decisions at the beginning of slot $t$, we denote the set of all active packets by $\mathcal A^\pi(t)$. For a packet $P_i\in\mathcal{A}^{\pi}(t)$, we denote its age, i.e., the elapsed time till time $t$ from its sampling time, by $v_{i}^{\pi}(t)$, and the number of remaining sub-packets to be received by the receiver with $r_{i}^{\pi}(t)$. If packet $P_i\in\mathcal{A}(t)$ is sampled at the beginning of time $t$, then $v_{i}^{\pi}(t)=0$ and $r_{i}^{\pi}(t)=k$. We denote the generation time of packet $P_i$ by $g_{i}^\pi$. At time $t$, we denote the number of channels employed to transmit the $j$th sub-packet of packet $P_i\in\mathcal{A}^{\pi}(t)$ by $c_{i,j}^{\pi}(t)$. Note that,
\begin{align}\label{eq:1}
    \sum_{i:P_i\in\mathcal A^\pi(t)} \sum_{j=1}^{k}c_{i,j}^\pi(t) \leq c,\qquad t\geq1.
\end{align}

For $P_i\in\mathcal A^\pi(t)$, let $d_i^\pi(t)$ denote the number of previously missing distinct sub-packets of $P_i$ successfully received in slot $t$. For every packet $P_i\in\mathcal A^\pi(t)\cap\mathcal A^\pi(t+1)$,
 \begin{align}
     r_{i}^{\pi}(t+1) =& r_{i}^{\pi}(t)-d_{i}^{\pi}(t),\\ v_{i}^{\pi}(t+1) =& v_{i}^{\pi}(t)+1. 
 \end{align}

At the end of each slot, the receiver retains the freshest information among its existing information and the packets decoded in that slot. Decoded packets and incomplete packets that are no fresher than the receiver's freshest information are removed from the active set. Let $\mathcal D^\pi(t+1)$ denote the set of incomplete packets discarded at the beginning of slot $t+1$. The corresponding updates are
\begin{align}
    &\mathcal I^\pi(t)=\{i:P_i\in\mathcal A^\pi(t),r_i^\pi(t)=d_i^\pi(t)\},\\
    &v_r^\pi(t+1) =\min\{v_r^\pi(t)+1,  \min_{i\in\mathcal I^\pi(t)} (v_i^\pi(t)+1)\},\label{eq:5}\\
    &\bar{\mathcal A}^\pi(t\!+\!1)\!=\!\{P_i\!\in\!\mathcal A^\pi(t)\!:\!d_i^\pi(t)\!<\!r_i^\pi(t), v_i^\pi(t)\!+\!1\!<\!v_r^\pi(t\!+\!1)\},\\
    &\mathcal A^\pi(t\!+\!1) \!=\!\bigl(\bar{\mathcal A}^\pi(t\!+\!1) \setminus\mathcal D^\pi(t\!+\!1)\bigr)\cup\{P_i:g_i^\pi
       \!=\!t\!+\!1\}.
\end{align}
Note that (\ref{eq:5}) shows the evolution of the age of the receiver. We consider that the minimum over an empty set gives $+\infty$.

We assume that the receiver starts with a fixed age $v_r^\pi(1)\in\mathbb{N}$, and the transmitter has no pending packets before its first sampling decision. Given these initial conditions, the average age of the receiver under a policy $\pi\in\Pi$ is
\begin{align}
    J^{\pi} = \limsup_{T\rightarrow\infty} \frac{1}{T}\sum_{t=1}^{T}  \mathbb{E}_{\pi}\left[v_{r}^{\pi}(t)\right].
\end{align}
We aim to study the following age minimization problem:
\begin{align}\label{eq:9}
&\inf_{\pi\in\Pi} \ J^\pi \nonumber \\ &\ \mathrm{s.t.} \  (\ref{eq:1}). 
\end{align} 

Since sampling incurs no cost, a freshly sampled packet for which no sub-packet is received in its sampling slot can be discarded without loss of optimality. If such a packet would later be served, it can instead be replaced at that time by a fresh packet. Both packets have all $k$ sub-packets missing. Using the same subsequent allocations and channel outcomes, the replacement can complete at the same time with a more recent sampling timestamp.
 
\begin{figure}[t]
    \centerline{\includegraphics[width =\columnwidth]{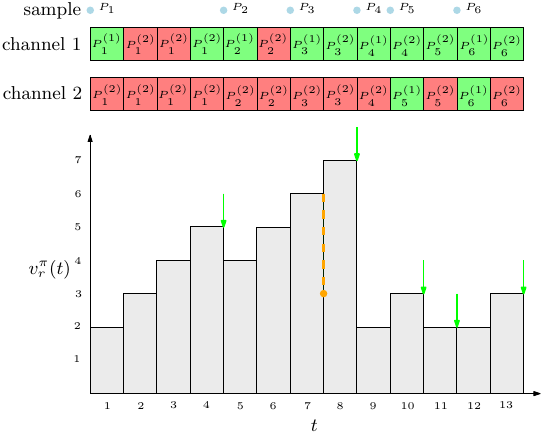}}
    \caption{Receiver age evolution for $k=c=2$. Green and red boxes indicate successful transmissions and erasures, respectively. Cyan circles mark sampling events, and green arrows mark packet decoding. The orange dotted line shows the alternative age trajectory when $P_2$ is not discarded.}
    \label{fig2}
    \vspace*{-0.4cm}
\end{figure}

Fig.~\ref{fig2} illustrates the age evolution for $k=c=2$. In slot $t=1$, the transmitter samples packet $P_1$ and transmits its two distinct sub-packets over the two channels. After the receiver obtains its first sub-packet, the transmitter continues serving the remaining sub-packet $P_1^{(2)}$ in slots $t=2$, $t=3$, and $t=4$. We call serving only the remaining sub-packets of a partially received packet \emph{continuation} and denote this action by $C$. The freshly sampled packets in slots $t=5$, $t=7$, and $t=9$ are also served by transmitting two distinct sub-packets. In slot $t=12$, however, the transmitter sends two copies of the first sub-packet of a fresh packet, one over each channel.

Discarding an incomplete packet and sampling a fresh packet is called \emph{restart} and is denoted by $R$. Before transmitting the fresh packet in slot $t=7$, the transmitter discards $P_2$, although one of its sub-packets has already been received. If $P_2$ had been retained and its remaining sub-packet transmitted over channel $1$ in slot $t=7$, the receiver would have decoded it at the end of that slot, and the receiver's age would then have decreased to $3$ at the beginning of slot $t=8$, as indicated by the orange dotted trajectory. The figure also illustrates an opportunity for an earlier restart: instead of continuing $P_1$ in slot $t=4$, the transmitter could have discarded it and sampled a fresh packet. Under the same channel outcomes, that packet could have been decoded by the end of slot $t=5$, giving a receiver age of $2$ at the beginning of slot $t=6$.

The transmitter can also retain an incomplete packet while sampling and serving a fresh packet. We call this action \emph{pipelining} and denote it by $P$. In slot $t=10$, one channel carries $P_4^{(2)}$, while the other carries $P_5^{(1)}$. A successful reception of $P_4^{(2)}$ completes $P_4$, whereas a successful reception of $P_5^{(1)}$ is retained for the subsequent decoding of $P_5$.

\section{Results}

\subsection{A Lower Bound on the Minimum Average Age}
Let $J^*$ denote the optimal value of the age-minimization problem in (\ref{eq:9}). Let us consider a system containing a single packet with all $k$ sub-packets initially missing. The packet is served until decoding using all $c$ channels in every slot. The channels are allocated as evenly as possible among the missing sub-packets. Specifically, if at least $c$ sub-packets remain missing, the transmitter sends $c$ distinct missing sub-packets. Otherwise, it first assigns one channel to each missing sub-packet in increasing order of their indices. It then repeats this order, assigning one additional channel to each missing sub-packet in turn until all channels are used. We call this as \emph{balanced allocation}. For example, if $k=3$, $c=5$, and only sub-packets $1$ and $3$ are missing, the five channels transmit sub-packets $1,3,1,3,1$, respectively. Let $T_k$ denote the number of slots required to decode the packet under this allocation, and define $M_k=\mathbb E[T_k]$. Let us define
\begin{align}
     m=\left\lceil\frac{k}{c}\right\rceil,\qquad
     a=\max\left\{1,\frac{k}{cq}\right\},\qquad
     \bar{a}=\lfloor a\rfloor.
     \label{eq:10}
\end{align}

\begin{theorem}\label{th:1}
    For every $k,c\geq1$ and $q\in(0,1]$, the optimal average age satisfies
    \begin{align}
        J^*\geq L_{k,c,q}:=\max\left\{M_k,\;m+\bar a-\frac{\bar a(\bar a+1)}{2a}\right\}. \label{eq:11}
\end{align}
\end{theorem}

Let $M_r$ denote the mean completion time under balanced allocation when $r$ sub-packets are initially missing, with $M_0=0$. Let $p_r(j)$ be the probability of receiving exactly $j$ distinct missing sub-packets in a slot when $r$ are missing. Let $\ell_{i,r}$ be the number of channels that balanced allocation assigns to the $i$th sub-packet when $r$ sub-packets are
missing. Its reception probability is $s_{i,r}=1-(1-q)^{\ell_{i,r}}$. By independence of the reception events, $p_r(j)$ is the coefficient of $z^j$ in $\prod_{i=1}^{\min\{r,c\}}(1-s_{i,r}+s_{i,r} z)$. The mean completion times satisfy
\begin{align} 
    M_r=\frac{1+\sum_{j=1}^{r}p_r(j)M_{r-j}}{1-(1-q)^c}, \qquad r=1,\ldots,k.\label{eq:n12}
\end{align}
By recursively applying (\ref{eq:n12}), we obtain $M_k$.

\subsection{Optimal Policy Structure for $k=c=2$}\label{subsec:b}
For $k=c=2$, every partially received packet has exactly one missing sub-packet. As stated in Theorem~\ref{th:2}, we can retain at most one partially received packet without loss of optimality by keeping the freshest one and discarding the others. We denote the state before the decisions in a slot by $(v_r,v_1)$, where $v_r$ is the receiver's age. If a partially received packet is present, $v_1$ is its age and satisfies $1\leq v_1<v_r$. Otherwise, we set $v_1=0$. We suppress the time and policy indices for simplicity of presentation.

In this case, action $C$ transmits the retained packet's missing sub-packet over both channels. Action $P$ transmits that missing sub-packet over one channel and a sub-packet of a fresh packet over the other. Action $R$ discards the retained packet, samples a fresh packet, and allocates both channels to the fresh packet. We call a policy $\pi$ stationary if it depends only on the state of the system and independent of time.

\begin{theorem}\label{th:2}
    For $k=c=2$ and $q\in(0,1]$, there exists a deterministic stationary policy $\pi^*$ that is optimal over all causal policies and retains at most the freshest partially received packet before each slot's new sampling decision. When no partially received packet is present, or when action $R$ is selected, $\pi^*$ transmits the two distinct sub-packets of one fresh packet. When a partially received packet is present, $\pi^\star$ exhibits the following structural properties:
    \begin{enumerate}
    \item[(i)] For a fixed packet age $v_i$, as the receiver's age $v_r$ increases, the selected action can change only in the order
    $R\rightarrow P\rightarrow C$.
    
    \item[(ii)] For a fixed receiver age $v_r$, as the packet age $v_i$ increases over $1\leq v_i<v_r$, the selected action can change only in the order
    $C\rightarrow P\rightarrow R$.
    
    \item[(iii)] For any valid state $(v_r,v_i)$, as the nonnegative integer $x$ increases, the selected action at $(v_r+x,v_i+x)$ can change only in the order
    $C\rightarrow P\rightarrow R$.
    \end{enumerate}
    In each ordering, action regions may be empty, therefore an intermediate action may be skipped.
\end{theorem}

The first property shows that increasing the receiver's age while keeping the packet age fixed favors action $C$. The other two properties show that increasing the packet age, either alone or together with the receiver's age, favors action $R$. These structural properties motivate our proposed $4$-threshold policies for general $k$ and $c$, presented next.

\subsection{$4$-Threshold Policies for General $k$ and $c$}
Inspired by Theorem~\ref{th:2}, we propose the policy $\bar\pi=\bar\pi_{\alpha,\beta,\gamma,\tau}$ for general $k$ and $c$. At the beginning of each slot, before the sampling, discarding, and transmission decisions, the policy retains at most two partially received packets. We represent the state by $(v_r,v_1,v_2,r_1,r_2)$, where $v_r$ is the receiver's age. When two packets are retained, $v_1$ and $v_2$ denote the ages of the older and fresher packets, respectively, and $r_1$ and $r_2$ denote their respective numbers of missing sub-packets. In this case, $1\leq v_2<v_1<v_r$. When only one packet is retained, its age and remaining sub-packet count are $v_1$ and $r_1$, respectively, and we set $v_2=r_2=0$. When no packet is retained, we set $v_1=v_2=r_1=r_2=0$. We suppress the time and policy indices for simplicity of presentation. The thresholds are integers satisfying $\alpha,\beta\geq m$ and $\gamma,\tau\geq0$. 

After discarding and sampling and before the transmission in a slot, we denote the state by $(v_r, \hat r_1,\hat r_2)$. The channel allocation for transmission on that slot occurs based on this state. If two packets are available for transmission, $\hat r_1$ and $\hat r_2$ denote the numbers of missing sub-packets of the older and fresher packets, respectively. If only one packet is available, $\hat r_1$ denotes its number of missing sub-packets and we set $\hat r_2=0$. 

If $\hat r_2=0$, only one packet is available for transmission. The transmitter assigns all $c$ channels to its missing sub-packets using the balanced allocation described in Subsection~\ref{subsec:b}. If $\hat r_2>0$, two packets are available for transmission. The sampling and discarding rules below ensure that the older packet has $\hat r_1<c$ missing sub-packets. The transmitter first assigns one channel to each missing sub-packet of the older packet. It then assigns $\min\{\hat r_2,c-\hat r_1\}$ channels to distinct missing sub-packets of the fresher packet. Any remaining channels are assigned to copies of the older packet's missing sub-packets, cycling through them in increasing order of their indices. We call this the \emph{joint allocation}.

The policy uses the beginning-of-slot state $(v_r,v_1,v_2,r_1,r_2)$
to decide which packets to discard and whether to sample a fresh packet. 
\begin{enumerate}
    \item[(i)] \textbf{No retained packet.} Sample a fresh packet and select it for transmission. The channel allocation state is $(v_r,k,0)$.
    \item[(ii)] \textbf{One retained packet with ${r_{1}\geq c}$.} If $v_{1}>\alpha$, discard it and apply rule (i) in the same slot. If $v_1\leq\alpha$, select the retained packet for transmission, giving the channel allocation state $(v_r,r_1,0)$.
    \item[(iii)] \textbf{One retained packet with ${r_{1}< c}$.} If $v_{1}>\beta$, discard it and apply rule (i) in the same slot. If $v_1\leq\beta$ and $v_r>\gamma$, select the retained packet for transmission, giving the channel allocation state $(v_r,r_1,0)$. If $v_1\leq\beta$ and $v_r\leq\gamma$, sample a fresh packet and select both packets for transmission, giving the channel allocation state $(v_r,r_1,k)$.
    \item [(iv)] \textbf{Two retained packets.} If $v_1r_1\leq\tau$, select both packets for transmission, giving the channel allocation state $(v_r,r_1,r_2)$. If $v_1r_1>\tau$, discard the older packet, leaving the fresher packet as the only retained packet. The resulting state is $(v_r,v_2,0,r_2,0)$. Apply rule (ii) in the same slot if $r_2\geq c$ and rule (iii) if $r_2<c$. 
\end{enumerate}
Once the packets have been selected, the transmitter applies the channel allocation rule above using $(v_r,\hat r_1,\hat r_2)$. Note that whenever two packets are selected for transmission, the older packet has $\hat r_1<c$ missing sub-packets.

After receiving feedback, the transmitter removes all decoded packets. For each incomplete packet, the transmitter discards it if its sampling time is no later than that of the freshest decoded packet available at the receiver. Otherwise, the transmitter retains the packet if and only if at least one of its sub-packets has been successfully received.

\begin{theorem}\label{th:3}
    For every $4$-threshold policy $\bar\pi$ with admissible thresholds
    $\alpha,\beta,\gamma,\tau$, the average age satisfies
    \begin{align}
        J_{\bar\pi} \leq \max\{\alpha,\beta,\tau\} +\frac{2m-1}{q^{\,k+c(m-1)}}. \label{eq:12}
    \end{align}
\end{theorem}

For finite thresholds, we derive an exact average age of the receiver under policy $\bar\pi$. We define $H=1+\max\{\alpha,\beta,\tau\}$ and $K=1+ \max\{H,\gamma\}$. We can show that the ages of the retained packets and the age of the receiver immediately after a delivery are bounded by $H$. We define a delivery epoch as the beginning of a slot immediately following a slot in which at least one packet is decoded. Thus, the capped receiver age, $\tilde{v}_{r}= \min\{v_r,K\}$, preserves all scheduling decisions and records the age of the receiver exactly at each delivery epoch.

For the given $q$ and policy $\bar\pi$, let $\mathcal S$ be the set of reachable capped states $(\tilde v_r,v_1,v_2,r_1,r_2)$ and $\mathcal E\subseteq\mathcal S$ be the set of reachable states at delivery epochs. Given the current state $s\in\mathcal S$, let $Q(s,s')$ be the probability that the next state is $s'\in\mathcal S$ and no packet is decoded in the slot. Similarly, let $B(s,e)$ be the probability that the next state is $e\in\mathcal E$ and at least one packet is decoded in the slot. A transition to $e\in\mathcal E$ without a delivery contributes to $Q(s,e)$. These probabilities are obtained by enumerating the sets of distinct sub-packets received in a slot. Given the channel allocation, a missing sub-packet assigned $\ell\geq 1$ channels is received with probability $1-(1-q)^\ell$, and reception events for distinct sub-packets are independent. The capped states observed at the beginnings of successive slots form a Markov chain on $\mathcal S$. Starting from $s\in\mathcal S$, let $X_s$ be the number of slots until the next delivery, including the slot in which the delivery occurs. Define the column vectors
$u,w\in\mathbb R^{|\mathcal S|}$ by
\begin{align}
     u(s)&=\mathbb E[X_s],&
     w(s)&=\mathbb E[X_s(X_s-1)],
     \quad s\in\mathcal S.
\end{align}
The states observed at successive delivery epochs form an embedded Markov chain on $\mathcal E$. Let $G(e,e')$ be the probability that, given state $e$ at a delivery epoch, the state at the next delivery epoch is $e'$. The embedded chain has a unique closed recurrent class. Let $\nu$ be the stationary distribution of $G$. The vectors $u$ and $w$ and the transition probabilities $G(e,e')$ are given by
\begin{align}
     u&=(I-Q)^{-1}\bm{1},\label{eq:n14}\\
     w&=2(I-Q)^{-1}Qu,\\
     G(e,e')&=\bigl[(I-Q)^{-1}B\bigr]_{e,e'},
     \quad e,e'\in\mathcal E.\label{eq:n16}
\end{align}
We can show that $(I-Q)$ is invertible thus (\ref{eq:n14})-(\ref{eq:n16}) are well-defined. Here, $\bm1$ denotes the column vector of ones. The average age of the receiver under policy $\bar\pi$ is
\begin{align}
     J_{\bar\pi}
     &=\frac{\sum_{e\in\mathcal E}
     \nu(e)\left[v_r(e)u(e)+\frac{1}{2}w(e)\right]}
     {\sum_{e\in\mathcal E}\nu(e)u(e)},
     \label{eq:13}
\end{align}
where $v_r(e)$ is the age of the receiver at state $e$.

\subsection{Policies with a Universal $2$-Approximation Guarantee}
We consider two special cases of the $4$-threshold policies: the completion policy $\bar\pi_\infty=\bar\pi_{\infty,\infty,0,0}$ and the age-cutoff policy $\bar\pi_A=\bar\pi_{A,A,0,0}$. Both policies devote all $c$ channels to one packet in each slot using balanced allocation. The completion policy serves a partially received packet until it is decoded. The age-cutoff policy retains a partially received packet if its age at the beginning of the slot is at most $A$. If its age exceeds $A$, the transmitter discards it and samples a fresh packet. 

Let $p_0=1-(1-q)^c$ denote the probability that at least one channel succeeds in a slot. Define the finite cutoff
\begin{align}
     A_0=\max\left\{
     m,\;
     \left\lceil
     (2p_0M_k+1)\left(M_k-\frac{1}{p_0}\right)
     \right\rceil
     \right\}.
     \label{eq:14}
\end{align}

\begin{theorem}\label{th:4}
    For all positive integers $k,c$ and $q\in(0,1]$, the completion
    policy satisfies
    \begin{align}
        J_{\bar\pi_\infty} \leq 2M_k-\frac{1}{p_0}. \label{eq:15}
    \end{align}
    For every integer $A\geq A_0$, the age-cutoff policy satisfies
    \begin{align}
        J_{\bar\pi_A} \leq 2M_k-\frac{1}{2p_0}. \label{eq:16}
    \end{align}
\end{theorem}

Since $J^\star\geq M_k$ by Theorem~\ref{th:1}, both upper bounds are strictly below $2J^\star$. Thus, both policies provide a $2$-approximation guarantee.

\bibliographystyle{unsrt}
\bibliography{references}

\end{document}